\documentclass[11pt]{article}
\usepackage[T1]{fontenc}
\usepackage{lmodern,amsmath,amssymb,amsthm,mathtools}
\usepackage[margin=1in]{geometry}
\usepackage{microtype,xcolor}
\usepackage[colorlinks=true,linkcolor=blue!55!black,citecolor=blue!55!black,urlcolor=blue!55!black]{hyperref}
\usepackage{enumitem}
\setlist{itemsep=3pt,topsep=4pt}
\setlist[itemize]{label=$\bullet$}
\DeclareMathSizes{10.95}{10.95}{8}{7}
\DeclareMathSizes{10}{10}{7}{7}
\DeclareMathSizes{9}{10}{7}{7}
\newtheorem{theorem}{Theorem}[section]
\newtheorem{lemma}[theorem]{Lemma}

\theoremstyle{remark}
\newcommand{\tr}{\operatorname{tr}}
\newcommand{\rank}{\operatorname{rank}}
\newcommand{\spec}{\operatorname{spec}}
\newcommand{\sgn}{\operatorname{sgn}}

\newcommand{\C}{\mathbb C}
\newcommand{\R}{\mathbb R}
\newcommand{\op}{\mathrm{op}}

\newcommand{\dd}{\,\mathrm d}
\newcommand{\score}{\mathcal D}
\newcommand{\bbT}{\mathbb T}

\hypersetup{pdftitle={A Lower Bound for Small Fourier Components in Orthogonal Computation},pdfauthor={Nir Ailon}}
\title{A Lower Bound for Small Fourier Components\\
       in Orthogonal Computation}
\author{Nir Ailon\\
  {\small NVIDIA}\\
  {\small\texttt{nailon@gmail.com\ or\ nailon@nvidia.com}}}
\date{15 December 2026}
\begin{document}
\maketitle
\pdfbookmark[1]{Foreword}{foreword}
\section*{Foreword}
For more than a decade I have been working on determining the complexity of the Fourier
transform computation. In the simplest
version of the model, all the data must fit in the input array, and a step
applies a unitary transformation to two coordinates in place. Over the
reals one can ask the same question using plane rotations. Every intermediate
matrix is then orthogonal and has condition number one. In 2013 I showed,
using a potential function called matrix entropy, that the normalized
Fourier transform requires $\Omega(n\log n)$ steps in this model
\cite{unitary}, which we call the \emph{orthogonal} computational model. This matches the order of the classical FFT of Cooley and
Tukey and, for the real binary Fourier transform, the fast Walsh--Hadamard
algorithm \cite{fft,walsh}.

The next step was to allow multiplication or division of a coordinate by
a nonzero constant. How much speed can one buy by sacrificing a little
conditioning? For each intermediate matrix, take the ratio of its largest
to its smallest singular value, and let $\kappa$ bound all these ratios.
A generalization of matrix entropy gave me a lower bound of
$\Omega(n\log n/\kappa)$ \cite{condition}. A later argument gave
$\Omega(n\log n/\sqrt\kappa)$ under a stronger, algebraic conditioning
hypothesis.\footnote{The algebraic condition number bounds the ordinary
condition number from above. See
\cite[Definitions 6 and 16, Lemma 8, and Theorem 9]{para}.}
In order to achieve that result, I defined a reduction from the $\kappa$-well conditioned model of computation to the orthogonal model of computation via a lift of general $\kappa$-well conditioned matrices to orthogonal matrices, and then using the entropy potential method the dependence on $\kappa$ in the lower bound was obtained.  One of the interesting points of this reduction was that the target Fourier matrix was mapped to a related orthogonal matrix of larger shape, with copies of the original Fourier matrix appearing as  low-energy perturbations of a matrix of low complexity.  In other words, the Fourier matrix elements were hiding in low order bits of the reduced target matrix.
So I wanted
to understand what the presence of the small coefficients themselves
could tell us.  

To this end, I proposed a simpler problem to isolate that question \cite{open}.
For the small-angle problem $n$ is the full number of real coordinates, and $F$ is the
symmetric, normalized Walsh--Hadamard matrix of order $n/2$. Write
$c=\cos\alpha$ and $s=\sin\alpha$. Consider the matrix
\[
 X_\alpha=\begin{pmatrix}cI&sF\\-sF&cI\end{pmatrix}.
\]
Since $F^TF=F^2=I$ and $c^2+s^2=1$, this matrix is orthogonal.  Note how the coefficients of $F$ appear as a low energy perturbation of the identity matrix.

\pagebreak[3]
If we give it two copies of the same vector, the two outputs are
\[
 X_\alpha\binom{x}{x}=\binom{cx+sFx}{cx-sFx}.
\]
Subtracting the outputs and dividing by $2s$ recovers $Fx$ in linear
arithmetic time. The duplicated input is a way to see what such a
circuit would buy us toward the goal os computing $Fx$.

The coefficient of $n\log_2(n/2)$ in the matrix entropy of $X_\alpha$ is
only $sin \alpha^2 \approx \alpha^2$, so the lower bound in the orthogonal computational model $\Omega(\alpha^2 n \log n)$. Intuitively, this cannot be tight:
 The Fourier coefficients are hiding in the low-order bits of the outputs,
and at the last readout, about $\log_2(1/\alpha)$ extra
bits of accuracy would buy back the lost precision. That seemed to me
little to pay for a quadratic in $\alpha$ saving in the operation count. Improving the bound to $\Omega(\alpha\  n \log n)$ was doable with a simple trick
 \cite[Section 2.1]{open}, but I still did not think that
dependence was right.

A recent theorem of OpenAI gives a lower bound of $\Omega(n\sqrt{\log n})$
for this problem, even at arbitrarily small nonzero angles $\alpha$
\cite[Theorem 1.1]{finite}. The result proved in what follows is
$\Omega(\sqrt{\sin\alpha}\,n\log n)$. It grows asymptotically faster than the transferred bound
whenever $\sin\alpha\log n\to\infty$. I suspect that the correct cost at small angles is of order
$n\log n/\log(1/\alpha)$ in the range where this expression
exceeds $n\sqrt{\log n}$.  The dependence on
the angle between these regimes is the question I would most like to
understand.

What follows was discovered and written by an AI agent using an OpenAI frontier language model.
It takes a different route from my matrix-entropy arguments. It uses
feedback and transfer functions from the theory of conservative linear
systems \cite{systems}, polynomial averaging from harmonic analysis, and the motion of
eigenvalues of unitary matrices from spectral perturbation theory.  The estimated cost of the AI automated research was under $\$10,000$
\begin{flushright}Nir Ailon\end{flushright}
\clearpage
\begin{center}
  \small\itshape
  The text from the abstract onward was written by an OpenAI
  frontier language model. 
\end{center}
\pdfbookmark[1]{Abstract}{paperabstract}
\begin{abstract}
How much of the cost of a Fourier transform survives when all its
coefficients appear at a small amplitude in an orthogonal map?
We consider $X_\alpha$, whose diagonal blocks are $\cos\alpha\,I$
and whose off-diagonal blocks are opposite signed copies of
$\sin\alpha$ times the normalized Walsh--Hadamard transform of order
$n/2$. We prove that every exact in-place circuit of real plane
rotations computing $X_\alpha$ uses at least
$(n/12)\sqrt{\sin\alpha}\log_2 n$ gates, uniformly for
$0<\alpha\le\pi/4$. The shifted matrix-entropy bound is linear in
$\sin\alpha$. Our proof studies the powers of a unitary matrix obtained
by inserting a phase at each gate. At any fixed path length, all powers
share a bound on the sum of their squared coefficients. We combine this
observation with a bound on how often a moving eigenvalue can cross $-1$.
\end{abstract}

\section{Introduction}
The normalized Fourier transform preserves Euclidean norm and spreads
the mass of each input coordinate equally among all output coordinates.
In an in-place unitary computation this spreading costs $\Omega(n\log n)$
gates \cite{unitary}. Consider now a transformation in which the
Fourier component carries only a fraction $s^2$ of the energy of each
input coordinate. The remaining energy stays on that same coordinate.
Ailon's small-angle problem \cite{open} asks how much computation the
Fourier component still forces as $s$ goes to zero.

\paragraph{Target and computational model.}
Let $n=2^{k+1}$ with $k\ge0$. The normalized Walsh--Hadamard matrix
$F=F_{n/2}$ has rows and columns indexed by binary strings of length $k$
and entries $F_{xy}=2^{-k/2}(-1)^{x\cdot y}$, with the inner product
taken modulo two. Thus $F^TF=I$ and each entry has magnitude
$\sqrt{2/n}$. With $c=\cos\alpha$ and $s=\sin\alpha$, put
\begin{equation}\label{eq:target}
 G=\begin{pmatrix}0&F\\-F^T&0\end{pmatrix},\qquad
 X_\alpha=e^{\alpha G}
 =\begin{pmatrix}cI&sF\\-sF^T&cI\end{pmatrix}.
\end{equation}
Here $G^T=-G$ and $G^2=-I_n$, which give both the exponential formula
and the addition rule $X_\alpha X_\beta=X_{\alpha+\beta}$.
The input occupies all $n$ real coordinates. A gate applies
$\left(\begin{smallmatrix}\cos v&\sin v\\-\sin v&\cos v\end{smallmatrix}\right)$
to any ordered pair and fixes the other coordinates. Its angle $v$ is
arbitrary. A circuit computes the target when its product is $X_\alpha$
on all of $\R^n$. We count gates in exact arithmetic.

\begin{theorem}\label{thm:main}
For every dyadic $n\ge2$ and every $0<\alpha\le\pi/4$, the number $m$ of
gates in any such circuit satisfies
\begin{equation}\label{eq:main}
 m\ \ge\ \frac{n}{12}\sqrt{\sin\alpha}\,\log_2 n .
\end{equation}
\end{theorem}
The constant is independent of the angle, which may vary with $n$.
Together with the rank and entropy bounds recalled below, this gives
\begin{equation}\label{eq:combined}
 m\ \ge\ n\max\left\{\frac12,\,
         \frac{\sqrt{s}}{12}\log_2 n,\,
         \frac{s}{2}\log_2(n/2)\right\}.
\end{equation}

\paragraph{What entropy sees.}
The matrix entropy of an orthogonal matrix $V$ is
\[
 \Phi(V)=-\sum_{i,j}|V_{ij}|^2\log_2 |V_{ij}|^2,\qquad 0\log 0=0.
\]
A gate changes this potential by at most two \cite{unitary}. Indeed, in
each column the gate redistributes a fixed squared mass across two
entries. The possible range of their entropy contribution has length at
most that mass, and summing the masses gives two. At our target this yields
\[
 \Phi(X_\alpha)=n h_2(s^2)+ns^2\log_2(n/2),
 \qquad h_2(p)=-p\log_2p-(1-p)\log_2(1-p).
\]
There is also a choice of starting point. Apply the same sequence of gates
to $X_{\pi/4-\alpha/2}$, obtaining $X_{\pi/4+\alpha/2}$
\cite[Section 2.1]{open}. The two squared sines are $(1-s)/2$ and
$(1+s)/2$. Their binary entropies agree by symmetry, so the potential
increases by exactly $ns\log_2(n/2)$. Thus
\begin{equation}\label{eq:entropy}
                    m\ge \frac{ns}{2}\log_2(n/2).
\end{equation}
For example, when $n\ge4$ the new term in \eqref{eq:combined}
is larger than \eqref{eq:entropy} whenever $s<1/36$.
The ratio grows on the order of $1/\sqrt{s}$ as $s$ tends to zero.

\paragraph{Comparison with unrestricted linear circuits.}
Recent work of OpenAI distinguishes this problem from Fourier
computation with unrestricted intermediate values. A scalar linear gate
in that model appends $au+bv$ for any available $u,v$ and real or complex
coefficients. Values can be kept for later use. The September work gives
a power saving over the FFT for the exact complex DFT \cite{explicit}.
For finite abelian Fourier transforms, the November theorem gives the
logarithmic exponent $1/2$ in the scalar model, including a lower bound of
order $N\sqrt{\log N}$ for a transform of order $N$ \cite[Theorem 1.1]{finite}.
The scalar lower bound applies regardless of the conditioning of any
particular implementation.

Here is the reduction needed for $X_\alpha$. Set the first input block
to zero and the second to $x$. A scalar circuit can simulate a rotation
with two gates, since each new coordinate is a weighted sum of the same
two old coordinates, both still available. In this restriction the first
block of the output is $sFx$. The scalar model allows multiplication by
a constant at readout, so $s$ and the Walsh normalization can both be
removed there. Zero inputs may simply be omitted from the linear forms.
Consequently a rotation circuit of size $m$ gives a scalar circuit of
size at most $2m$ for the binary Fourier transform on $k$ bits. Its
characters take values $\pm1$, so the field hypothesis of the theorem
holds over $\R$. For all sufficiently large $n$ this gives, uniformly
for $s>0$ in our range,
\begin{equation}\label{eq:comparison}
 m=\Omega\!\left(n\max\{\sqrt{\log n},\sqrt{s}\log n\}\right).
\end{equation}
The ratio of the second term to the first is $\sqrt{s\log n}$. For
example, at $s=1/\sqrt{\log n}$ the spectral term has exponent $3/4$ in
$\log n$. At $s=1/\log n$ the two terms have the same order. Only the
first term in \eqref{eq:comparison} uses the external Fourier theorem.

\paragraph{Why look at powers?}
Running a circuit $p$ times gives $X_{p\alpha}$ at a cost of $pm$ gates.
Choosing $p$ of order $1/\alpha$ brings the angle up to constant size,
but dividing a lower bound for the repeated circuit by $p$ loses the
same factor. We use many powers together. The distinction is between
the number of times a path passes through the circuit and the total
number of gates that path visits. At a fixed number of visits the
paths for different powers can be counted in one sparse matrix.

\paragraph{Proof idea.}
Fix a circuit computing the target. Multiply each of the two outputs of
each gate by $e^{it}$. As $t$ varies this gives a unitary matrix $M_t$
with $M_0=X_\alpha$. The two target eigenvalues $e^{\pm i\alpha}$ mark
two orthogonal subspaces. We measure how closely the upper and lower
semicircles of the moving spectrum of $M_t$ still pick out those same
subspaces. The resulting signed trace $\score(t)$ equals one at $t=0$.

We obtain two estimates for an average of this score near zero.
The first uses the sine series of the function that distinguishes the
two semicircles. Its odd harmonics give the powers $M_t^p$ for odd $p$.
Closing the outputs back to the inputs lets us control all powers
at a fixed frequency by Parseval's identity. The resulting estimate
makes the average small for a suitable nonnegative trigonometric
polynomial of degree close to $\log_2 n$.

For the second estimate put $b=2m/n$. The score stays positive on an
interval of width of order $s/b$. Its negative part is at most
$O(b|t|)$, with no loss as $s$ tends to zero. The key point is that
negative correlation requires crossings of the distant point $-1$,
even when the eigenvectors move. A Cayley transform proves this by
comparing quadratic forms on fixed vectors. The averaging polynomial
has height of order $\log n$ near zero and first absolute moment of
order $1/\log n$. In the range where the entropy bound does not already
suffice, the positive contribution is therefore at least of order
$s(\log n)/b$, while cancellation costs at most order $b/\log n$.
Their balance gives the square root.

\section{Preliminaries and physical accounting}\label{sec:prelim}
Logarithms are to base two unless $\ln$ is written. A star denotes
conjugate transpose and a bar denotes entrywise conjugation. The
complex matrices below are used to analyze a real circuit. We write
$\|\cdot\|_\op$ for the operator norm and
$\|A\|_*=\sum_j\sigma_j(A)$ for the nuclear norm.
We use unitary invariance of both norms and the inequality
$|\tr(AB)|\le\|A\|_\op\|B\|_*$. All circle integrals use
$\dd\mu(t)=\dd t/(2\pi)$ on $[-\pi,\pi]$. Functions of normal matrices
are defined by applying the scalar function to the eigenvalues in an
orthonormal eigenbasis.

Write $U=X_\alpha$ throughout the proof. Put
\begin{equation}\label{eq:notation}
 L=\log_2 n,\qquad k=L-1,\qquad q=2m,\qquad b=q/n,\qquad s=\sin\alpha .
\end{equation}
The $n/2=2^k$ coordinates in either half of the input are indexed by
$k$ bits. The number $q$ counts scalar gate outputs, two per gate, and
$b$ is the mean number of gate participations per coordinate.

\begin{lemma}\label{lem:rank}
Every exact circuit has $m\ge n/2$. In particular $b\ge1$, and every
physical coordinate participates in at least one gate.
\end{lemma}
\begin{proof}
Writing $U=X_\alpha$ gives
$(U-I)^T(U-I)=2(1-c)I_n$, which has rank $n$.
Write $R_j$ for the $j$th gate, $L_0=I$ and $L_j=R_j\cdots R_1$.
The telescoping sum
$U-I=\sum_j(R_j-I)L_{j-1}$ has rank at most $2m$.
An untouched row would remain a row of the identity, whereas the
corresponding diagonal entry of $U$ is $c<1$.
\end{proof}

\section{A phase variable for the gates}
Let $P_j$ project onto the two coordinates active at gate $j$.
For $z\in\C$ put
\[
 D_j(z)=I-P_j+zP_j,\qquad
 M(z)=D_m(z)R_m\cdots D_1(z)R_1.
\]
For $|z|=1$ every factor is unitary. Put $M_t=M(e^{it})$, so
$M_0=M(1)=U$. The subscript denotes the circle parameter.
The polynomial value $M(0)$ will be zero, since every wire is touched.
The same phase multiplies the two output values of each gate.
Each entry of $M(z)$ is a polynomial. Along a path between an input
and an output, each gate visited contributes one power of $z$. Two
paths from the same input can have different lengths, and their
contributions to an entry must then be kept at different degrees.

\begin{lemma}\label{lem:det}
For every real $t$,
\begin{equation}\label{eq:perturb}
       \det M_t=e^{iqt},\qquad \|M_t-U\|_*\le q|t|.
\end{equation}
\end{lemma}
\begin{proof}
Each rotation has determinant one. Each phase factor contributes
$e^{2it}$ to the determinant. To compare $M_t$ with $U$, change the
factors $R_j$ into $D_j(e^{it})R_j$ one at a time. At the $j$th change
the difference of the two products has the form
\[
              V(e^{it}-1)P_jR_j W
\]
for unitary matrices $V,W$ comprising the factors after and before
gate $j$. The two nonzero singular values of $P_j$ are both one.
The change therefore has nuclear norm $2|e^{it}-1|\le2|t|$.
The triangle inequality over the $m$ changes gives the claim.
\end{proof}

\section{Opening the circuit at its scalar outputs}\label{sec:ports}
The matrix $M(z)$ describes the whole circuit on $n$ coordinates. It can
be dense even when each gate mixes just two values. To use that
two-coordinate restriction, we build another matrix whose coordinates
are the individual gate outputs. One multiplication by this matrix
advances a value only as far as the next gate using its wire.

\subsection{Cutting and reconnecting the wires}
Number the gates $1,\ldots,m$ in execution order. If gate $j$ acts on
coordinates $a_j,b_j$, it produces two numbers, one at each coordinate.
Call the two positions $(j,1)$ and $(j,2)$ its \emph{scalar output
positions}. There are $q=2m$ positions. A physical coordinate is also
called a wire. Between two consecutive gates touching it, its value
stays unchanged.

Cut the connection immediately after every scalar output position.
Let $w_{j,c}$ denote the number produced by the corresponding gate
before the cut (the \emph{recorded value}), and let $v_{j,c}$ be an
independently specified number placed after the cut (the
\emph{injected value}). At this stage we do not set $v=w$.
Let $x\in\C^n$ be the original input and $y\in\C^n$ the final output.
Each gate input is now either the original $x_a$, if this is the first
gate on wire $a$, or the injected value at the most recent preceding
output position on that wire. Apply the actual gate rotation to its
two such inputs. The two resulting numbers are $w_{j,1},w_{j,2}$.
Finally $y_a$ is the injected value at the last position on wire $a$.
Every wire has such a position by Lemma~\ref{lem:rank}.

These instructions define real matrices
\[
 A\in\R^{q\times q},\quad B\in\R^{q\times n},\quad
 C\in\R^{n\times q}
\]
uniquely by
\begin{equation}\label{eq:colligation}
 w=Av+Bx,\qquad y=Cv,\qquad
 \begin{pmatrix}w\\y\end{pmatrix}
 =\underbrace{\begin{pmatrix}A&B\\C&0\end{pmatrix}}_{\mathcal U}
   \begin{pmatrix}v\\x\end{pmatrix}.
\end{equation}
There is no direct $x$ contribution to $y$ since every final value is read
after at least one cut.

\paragraph{A two-gate example.}
On three wires let the first rotation act on $(1,2)$ and the second on
$(2,3)$. Write $c_j,s_j$ for their cosines and sines. Order the four
cuts as the two outputs of gate 1 followed by the two outputs of
gate 2. The full list of equations is
\[
 \begin{array}{ll}
 w_1=c_1x_1+s_1x_2,&w_2=-s_1x_1+c_1x_2,\\
 w_3=c_2v_2+s_2x_3,&w_4=-s_2v_2+c_2x_3,
 \end{array}
 \qquad y=(v_1,v_3,v_4)^T .
\]
Only $v_2$ enters a gate after its cut. Thus $A$ has just one
potentially nonzero column, while $C$ selects the other three
positions. Setting $v_j=zw_j$ in the example gives
$y_2=z^2c_2(-s_1x_1+c_1x_2)+zs_2x_3$. The different powers in one
output row record exactly which input paths visited both gates.

\paragraph{Why the large block matrix is orthogonal.}
Each source among the $q$ injected values and the $n$ original inputs
is used exactly once. Along its physical wire it goes either to the
next gate input or to the final output, but never both. Conversely
each of the $2m=q$ gate inputs and $n$ final outputs has exactly one
such source. Thus a permutation routes the $q+n$ sources to these
positions. Apply the $m$ disjoint two-by-two rotations on the gate
input pairs, and leave the final outputs untouched. Reorder the
outputs into $(w,y)$. All three operations preserve squared norm,
which proves orthogonality of $\mathcal U$ in \eqref{eq:colligation}.

\paragraph{Three consequences.}
The matrix $C$ selects the $n$ distinct last output positions, so
$CC^*=I_n$. A last output position is never subsequently used by a
gate, so its column in $A$ vanishes. Hence $AC^*=0$. Finally $w_j$
can depend on $v_i$ only when gate $i$ is earlier than gate $j$.
Therefore $A$ is strictly lower block triangular and $A^m=0$.
We shall use
\begin{equation}\label{eq:open-relations}
 CC^*=I_n,\qquad AC^*=0,\qquad A^m=0.
\end{equation}

\paragraph{Reconnecting the cuts.}
The requirement $v=zw$ supplies $z$ times each recorded gate output
to its subsequent destination. For $z=1$ it reconnects the original
circuit exactly. For general $z$ it gives the modified product
already denoted by $M(z)$. Algebraically,
$v=z(Av+Bx)$, so
\begin{equation}\label{eq:transfer}
 y=zC(I-zA)^{-1}Bx=M(z)x.
\end{equation}
Here $(I-zA)^{-1}=\sum_{j=0}^{m-1}z^jA^j$ exists for every complex
$z$, because $A^m=0$. This proves that the physical phase-modified
product equals the stated transfer polynomial and that $M(0)=0$.

\subsection{Closing the outputs back to the inputs}
There are two ways to count a path through a circuit that is allowed to
repeat. Its length counts individual gate visits. We can also count how
many times the path passes from a final output to the input of the next
copy. Call these feedback connections the \emph{seam}. Retain $z$ for
the first count and introduce a second variable $\eta$ for the second.
For $\eta\in\bbT=\{z:|z|=1\}$, feed physical outputs back to inputs by
$x=\eta Cv$. The resulting one-step map on the values at the cuts is
\begin{equation}\label{eq:walk}
 W_\eta=A+\eta BC.
\end{equation}
It is unitary. Indeed use $x=\eta Cv$ in the norm-preserving
map \eqref{eq:colligation}. Its input norm squared is
$\|v\|^2+\|Cv\|^2$ and its output norm squared is
$\|W_\eta v\|^2+\|Cv\|^2$. Cancellation gives
$\|W_\eta v\|=\|v\|$. A square isometry in finite dimension is unitary.

Each row of $W_\eta$ has at most two nonzero positions. It represents one
scalar gate output formed from two scalar sources, and the seam
connection replaces each original input by the value at the last
cut on that wire.
Each source is routed to one gate-input coordinate and can affect
only that gate's two outputs, so each column also has at most two
nonzero positions. There is a single common support pattern with
these bounds for all $|\eta|=1$ because the underlying source connections
are independent of $\eta$. Zeros or cancellations
can only reduce the actual support.

\subsection{A coefficient identity for the two counts}
A power $W_\eta^\ell$ advances all gate positions by $\ell$ steps. The
quantity visible to the original $n$ coordinates is its compression
$CW_\eta^\ell C^*$. Here $C^*$ places an $n$-vector at the final cut on
each wire, and $C$ reads precisely those cuts after the steps. We
need an identity for all lengths $\ell$ at once. Their generating
function is
\[
 \sum_{\ell\ge0}z^\ell CW_\eta^\ell C^*
   =C(I-zW_\eta)^{-1}C^*,\qquad |z|<1 .
\]
This explains the choice of source in the following linear system.
Fix $u\in\C^n$ and $|z|<1$. The unknown is a vector of values at the $q$ cuts, denoted here by $p\in\C^q$ in
\[
 (I-zW_\eta)p=C^*u.
\]
This has a unique solution because $W_\eta$ is unitary and
$\|zW_\eta\|_\op<1$. Multiplying out gives $p=C^*u+zW_\eta p$.
Thus the source contributes $C^*u$ at length zero, and every
additional term comes from advancing once more through the network.
Its compressed value is
$Cp=C(I-zW_\eta)^{-1}C^*u$. Substituting
$W_\eta=A+\eta BC$ gives
\[
 (I-zA)p=C^*u+z\eta B(Cp).
\]
Multiplying first by $(I-zA)^{-1}$ and then by $C$ gives
\[
 Cp=C(I-zA)^{-1}C^*u+\eta zC(I-zA)^{-1}B(Cp).
\]
Since $AC^*=0$, we have $(I-zA)C^*=C^*$, and hence
$(I-zA)^{-1}C^*=C^*$. Using $CC^*=I$ and
\eqref{eq:transfer} now gives, without omitting the source term,
\[
 Cp=u+\eta M(z)Cp.
\]
For every $u$ we have therefore constructed a solution to
$(I-\eta M(z))Cp=u$. In finite dimension this means that
$I-\eta M(z)$ is invertible. It follows that
\begin{equation}\label{eq:resolvent}
 C(I-zW_\eta)^{-1}C^*=(I-\eta M(z))^{-1}.
\end{equation}

For a matrix polynomial $P(\eta)=\sum_a\eta^aH_a$, the notation
$[\eta^j]P$ means $H_j$, the coefficient matrix multiplying $\eta^j$.
Expanding both sides of \eqref{eq:resolvent} at $z=0$ gives
\[
 \sum_{\ell\ge0}z^\ell CW_\eta^\ell C^*
   =\sum_{j\ge0}\eta^jM(z)^j.
\]
We may read these as formal series in $z$. Since $M(0)=0$,
for any fixed degree $\ell$, only $j\le\ell$ contributes on the
right. Comparing coefficients of $z^\ell\eta^j$ gives
\begin{equation}\label{eq:coefficient}
 [\eta^j]CW_\eta^\ell C^*=[z^\ell]M(z)^j,
 \qquad \ell,j\ge0.
\end{equation}
For example, $(A+\eta BC)^2=A^2+\eta(ABC+BCA)+\eta^2BCBC$.
The coefficient of $\eta$ sums walks that used the feedback connection
on exactly one of their two steps, in either order. At length two,
\eqref{eq:coefficient} says their compression is the coefficient of
$z^2$ in one copy of $M(z)$. The same interpretation holds at every
length, including repeated traversals.
An equality on all $|\eta|=1$ identifies the coefficient polynomials
in $\eta$, so no extension of the unitary construction to arbitrary
seam magnitudes is needed.

\subsection{All powers at a fixed path length}\label{sec:allpowers}

Fix $\ell\ge1$ and put $B_{\ell,p}=[z^\ell]M(z)^p$ for $p\ge0$.
The two indices count visits to gates and completed traversals,
respectively. For the rest of the proof we use the coefficient
identity \eqref{eq:coefficient} in the form
\begin{equation}\label{eq:allpowers}
 C W_\eta^\ell C^*=\sum_{p=1}^{\ell}\eta^p B_{\ell,p}.
\end{equation}
The missing $p=0$ term is $[z^\ell]I=0$. Powers $p>\ell$ contribute
nothing, since each traversal takes at least one step.

\begin{lemma}\label{lem:rows}
Fix a terminal row $i$ and a length $\ell\ge1$. There is a set
$J_{i,\ell}$ of at most $2^\ell$ input coordinates containing the
supports of row $i$ of \emph{all} the $B_{\ell,p}$. Furthermore,
\begin{equation}\label{eq:row}
                 \sum_{p=1}^\ell \|e_i^*B_{\ell,p}\|_2^2\le1.
\end{equation}
\end{lemma}
\begin{proof}
From the last cut on wire $i$, follow the possible predecessors
backwards for exactly $\ell$ steps. At each step there are at most
two choices, independent of $\eta$. Keep the initial cuts reached
this way that belong to the range of $C^*$, and let $J_{i,\ell}$
list their wire indices. Outside this set the left side of
\eqref{eq:allpowers} has a zero in row $i$ for every $\eta$, so
every coefficient on the right has the same zero.

Next set $\eta=e^{iu}$. The matrix on the left in
\eqref{eq:allpowers} is a compression of a unitary, so each of
its rows has Euclidean norm at most one. Squaring that norm and
integrating gives
\[
 1\ge\int\Big\|\sum_{p=1}^\ell e^{ipu}e_i^*B_{\ell,p}\Big\|_2^2\dd\mu(u)
   =\sum_{p=1}^\ell\|e_i^*B_{\ell,p}\|_2^2 .
\]
The cross terms vanish because $\int e^{i(p-p')u}\dd\mu(u)=0$
for $p\ne p'$. This is Parseval's identity for a vector polynomial.
\end{proof}

For instance, a path taking four steps might visit four gates in one
traversal, or two gates in each of two traversals. These possibilities
contribute to different coefficients of the same row polynomial.
Bounding each row separately by one would lose the information in
\eqref{eq:row}.

\section{The signed spectral score and its locality bound}
The matrix
\[
 S=-iG
\]
is a Hermitian involution with trace zero. Indeed, skew symmetry
of $G$ gives $S^*=S$, and $G^2=-I$ gives $S^2=I$. The eigenvalues of
$S$ are therefore $+1$ and $-1$, and its zero diagonal gives them equal
multiplicity. Since $U=cI+isS$, these two eigenspaces of $S$ are also
the two target eigenspaces. Its spectral projections
$P_\pm=(I\pm S)/2$ have rank ${n/2}$, and
$U=e^{i\alpha}P_++e^{-i\alpha}P_-$.
Every nonzero entry of $S$ has magnitude $1/\sqrt {n/2}$.
For a Hermitian matrix $Y$, let $\sgn(Y)$ be the matrix obtained
by replacing its positive, zero and negative eigenvalues by $1,0,-1$,
respectively. Define
\begin{equation}\label{eq:score}
 Y_t=\frac{M_t-M_t^*}{2i},\qquad H_t=\sgn(Y_t),\qquad
 \score(t)=\frac1n\tr(SH_t).
\end{equation}
If $M_tv=e^{i\phi}v$, then $Y_tv=\sin(\phi)v$ and
$H_tv=\sgn(\sin\phi)v$. Thus $H_t$ assigns sign $+1$ to the upper
open semicircle, $-1$ to the lower one and $0$ to the two real
points. In particular $Y_0=sS$, so $H_0=S$ and $\score(0)=1$.
More explicitly, if $v_j$ is any orthonormal eigenbasis of $M_t$ with
eigenphases $\phi_j$, then
\[
 \score(t)=\frac1n\sum_{j=1}^n
    \sgn(\sin\phi_j)
    \bigl(\|P_+v_j\|^2-\|P_-v_j\|^2\bigr).
\]
The factor in parentheses measures overlap with the two \emph{fixed}
target spaces, so a vector mixing the spaces contributes a value
between $-1$ and $1$. The expression is independent of the choice of
basis in a multiple eigenspace because its sign is constant there.
Also $|\score(t)|\le\|S\|_*\|H_t\|_\op/n\le1$.
It is real because
$\overline{\tr(SH_t)}=\tr((SH_t)^*)=\tr(H_tS)=\tr(SH_t)$.

The coefficient matrices of $M(z)=\sum_a M^{[a]}z^a$ are real.
Entrywise conjugation of the sum at $z=e^{it}$ replaces $e^{iat}$ by
$e^{-iat}$ in each term. Hence
$M_{-t}=\overline{M_t}$. Spectral conjugation interchanges the two
semicircles, so $H_{-t}=-\overline{H_t}$. As $\overline S=-S$,
\[
 \score(-t)=-\tr(S\overline{H_t})/n
   =\overline{\tr(SH_t)}/n=\score(t).
\]

\subsection{The odd powers of the circuit}
The addition law in \eqref{eq:target} gives, for every integer $p\ge1$,
\begin{equation}\label{eq:powers}
 U^p=X_{p\alpha}=\cos(p\alpha)I+i\sin(p\alpha)S,\qquad
 \frac{1}{n}\Im\tr(SU^p)=\sin(p\alpha).
\end{equation}
At general $t$, all odd powers $M_t^p$ occur in the score. To see
this, let $g(\phi)=\sgn(\sin\phi)$. The function is odd. Its sine
coefficient at $p\ge1$ is
\[
 \frac{2}{\pi}\int_0^\pi\sin(p\phi)\dd\phi
   =\frac{2(1-(-1)^p)}{\pi p}.
\]
We will use the resulting expansion
\begin{equation}\label{eq:series}
 \score(t)=\frac{4}{\pi n}
    \sum_{\substack{p\ge1\\ p\ {\rm odd}}}
                  \frac{\Im\tr(SM_t^p)}{p}
\end{equation}
in the sense of Fej\'er means. At $t=0$ this is exactly the sine
series for $g(\alpha)=1$ by \eqref{eq:powers}.

Here are details justifying the series and the subsequent integrations.
For $N\ge1$ form the trigonometric polynomial
\begin{align*}
 g_N(\phi)
 &=\int g(\phi-u)\frac1N
                  \Big|\sum_{a=0}^{N-1}e^{iau}\Big|^2\dd\mu(u)\\
 &=\frac4\pi\sum_{\substack{1\le p<N\\ p\ {\rm odd}}}
                 \left(1-\frac pN\right)\frac{\sin(p\phi)}p.
\end{align*}
Expanding the square gives the weights $1-p/N$. The kernel is
nonnegative and has integral one. On $\delta\le |u|\le\pi$, for
any fixed $0<\delta<\pi$, geometric summation bounds it by
$1/(N\sin^2(\delta/2))$. Thus $|g_N|\le1$ and $g_N\to g$ at every
continuity point. At either jump $g_N$ is exactly zero by symmetry.

Apply $g_N$ to the eigenangles of $M_t$. Since there are finitely
many, the resulting matrices converge in operator norm to $H_t$.
For each $p$, the matrix corresponding to $\sin(p\phi)$ is
$(M_t^p-(M_t^p)^*)/(2i)$. Its trace against $S$ is
$\Im\tr(SM_t^p)$ by $S^*=S$ and cyclicity of trace. This proves
\eqref{eq:series}. The approximating scores have absolute value at
most one, justifying passage to the limit in their integrals by
bounded convergence.

\subsection{A bound for each Fourier coefficient}
For an integrable function $f$ on the circle write
$\widehat f_\ell=\int f(t)e^{-i\ell t}\dd\mu(t)$.
The two uses of Fourier analysis here have different roles.
The index $p$ in \eqref{eq:series} is a Fourier frequency in the
eigenangle variable $\phi$. The index $\ell$ below is a Fourier
frequency in the parameter $t$ shared by all gate outputs.

\begin{lemma}[Locality]\label{lem:locality}
We have $\widehat{\score}_0=0$ and, for $\ell\ge1$,
\begin{equation}\label{eq:locality}
         |\widehat{\score}_{-\ell}|=|\widehat{\score}_\ell|
                       \le 2^{(\ell-L)/2}.
\end{equation}
\end{lemma}
\begin{proof}
The polynomial $M(z)^p$ starts in degree at least $p$. Hence
$\tr(SM_t^p)$ contains only frequencies $\ell\ge p$, and its
complex conjugate contains only frequencies $\ell\le-p$.
Taking the imaginary part introduces no constant term. For a positive
frequency $\ell$ only the first of these two expressions contributes,
with multiplier $1/(2i)$. Thus \eqref{eq:series} gives the finite formula
\begin{equation}\label{eq:mode}
 \widehat{\score}_\ell=\frac1n\tr(S R_\ell),\qquad
 R_\ell=\frac{2}{\pi i}
       \sum_{\substack{1\le p\le\ell\\p\ {\rm odd}}}\frac{B_{\ell,p}}p.
\end{equation}
Indeed, in the Fej\'er means only the finitely many weights with
$p\le\ell$ matter, and each tends to one.

By Cauchy--Schwarz and \eqref{eq:row},
\[
 \|e_i^*R_\ell\|_2^2
 \le\frac4{\pi^2}\left(\sum_{p\ge1,\ p\ {\rm odd}}\frac1{p^2}\right)
                  \sum_{p=1}^\ell\|e_i^*B_{\ell,p}\|_2^2
 \le\frac12 .
\]
The first factor including $4/\pi^2$ is the squared mass of the
positive Fourier coefficients of $g$. It is $1/2$ by Parseval,
since $g$ is real, has mean zero and has squared norm one.
Each row is supported on $J_{i,\ell}$ by Lemma~\ref{lem:rows}.
Every entry of $S$ has magnitude at most $2^{-k/2}$. Hence
\begin{align*}
 \frac1n|\tr(SR_\ell)|
 &\le\frac1n\sum_{i=1}^n
      \|e_i^*R_\ell\|_2
      \left(\sum_{j\in J_{i,\ell}}|S_{ji}|^2\right)^{1/2}\\
 &\le 2^{-1/2}\,2^{\ell/2}\,2^{-k/2}=2^{(\ell-L)/2}.
\end{align*}
Here we expanded $\tr(R_\ell S)$ by rows. The negative-frequency
bound follows because $\score$ is real.
\end{proof}

\section{Positive correlation near the target}\label{sec:core}
At $t=0$ the Hermitian matrix $Y_0=sS$ has eigenvalues $s$ and $-s$.
We can bound the loss in score directly by the change in $Y_t$,
even when some eigenvalues pass through zero.

\begin{lemma}\label{lem:core}
For every real $t$,
\begin{equation}\label{eq:core}
                   \score(t)\ge1-\frac{2b|t|}{s}.
\end{equation}
\end{lemma}
\begin{proof}
In an eigenbasis of $Y_t$, the sign matrix $H_t$ chooses the sign
of each eigenvalue to maximize its contribution to the trace. In
particular
\[
 \tr(H_t Y_t)=\|Y_t\|_*\ge\tr(SY_t),
\]
since the diagonal entries of $S$ in this basis lie in $[-1,1]$.
On the other hand $\tr((S-H_t)Y_0)=ns(1-\score(t))$. Subtracting
the nonpositive number $\tr((S-H_t)Y_t)$ can only increase this
quantity, so
\begin{align*}
 ns(1-\score(t))
 &\le \tr\big((S-H_t)(Y_0-Y_t)\big)\\
 &\le 2\|Y_0-Y_t\|_*\le 2\|U-M_t\|_*\le 2q|t|.
\end{align*}
We used $\|S-H_t\|_\op\le2$, the triangle inequality applied to
the definition of $Y_t$, and \eqref{eq:perturb}. Divide by $ns$.
\end{proof}

\section{Negative correlation and crossings at \texorpdfstring{$-1$}{-1}}\label{sec:negative}

For a single gate on $n=2$ coordinates, $M_t=e^{it}X_\alpha$.
The eigenvectors stay fixed and the two phases are $t+\alpha$
and $t-\alpha$. On $[0,\pi]$ the score starts at one, falls to
$1/2$ at $t=\alpha$ and is zero for $\alpha<t<\pi-\alpha$.
It becomes $-1/2$ at $t=\pi-\alpha$ and $-1$ thereafter.
Passing through $+1$ can destroy the initial correlation quickly.
To make the score negative, one of the eigenvalues has to travel
all the way to $-1$.

In a general circuit the eigenvectors move. Even if we knew the exact
number of eigenvalues in each semicircle, the score would still depend
on the overlap of their eigenspaces with the two target spaces.
We need a comparison that holds for \emph{fixed test vectors} while
the spectrum moves. This is the reason to introduce the Cayley
transform. Cutting the circle at $-1$ will also let us measure the
cost of each failure of the comparison.

\subsection{The Cayley transform as a sum with fixed matrix coefficients}

Call $t$ regular if $-1$ is absent from the spectrum of $M_t$.
At a regular time set
\begin{equation}\label{eq:cayley}
 T_t=i(I-M_t)(I+M_t)^{-1}=2i(I+M_t)^{-1}-iI.
\end{equation}
An eigenvalue $e^{i\phi}$ of $M_t$ becomes $\tan(\phi/2)$ on the
same eigenvector. Thus $T_t$ is Hermitian, its positive and negative
eigenvalues correspond to the two open semicircles, and
\begin{equation}\label{eq:initialT}
                         T_0=\tan(\alpha/2)S.
\end{equation}
The set of times in $[-\pi,\pi]$ at which $M_t$ has a real eigenvalue
is finite. Indeed, $\det(I+M(z))$ and $\det(I-M(z))$ are polynomials
with constant term one, since $M(0)=0$.

We now use the same feedback matrix as in Section~\ref{sec:ports},
this time fixing $\eta=-1$. Write $W=W_{-1}=A-BC$. For each distinct
eigenvalue $\lambda=e^{i\psi_\lambda}$ of $W$, let $E_\lambda$ be its
orthogonal spectral projection and put $D_\lambda=CE_\lambda C^*$.
These matrices are fixed, positive semidefinite, and sum to $I$.

\begin{lemma}\label{lem:poles}
At every regular time,
\begin{equation}\label{eq:cot}
 T_t=\sum_{\lambda\in\spec(W)}
       c_\lambda(t)D_\lambda,\qquad
 c_\lambda(t)=-\cot\!\left(\frac{t+\psi_\lambda}{2}\right).
\end{equation}
A pole occurs at $u$ precisely when $-1$ is an eigenvalue of $M_u$.
The singular term has the form
\begin{equation}\label{eq:residue}
 T_{u+\delta}=-\frac{2}{\delta}D_{e^{-iu}}+O(1),
 \qquad
 \rank D_{e^{-iu}}=\dim\ker(I+M_u).
\end{equation}
\end{lemma}
\begin{proof}
First we check that compression by $C$ preserves the multiplicity
of each pole. For $|z|=1$ the map $v\mapsto Cv$ is an isomorphism
\[
              \ker(I-zW)\ \longrightarrow\ \ker(I+M(z)).
\]
Indeed, if $v=zWv$, then $(I-zA)v=-zBCv$, so
\[
                 v=-z(I-zA)^{-1}B Cv .
\]
The right side shows injectivity on the indicated kernel. Applying $C$
gives $Cv=-M(z)Cv$ by \eqref{eq:transfer}. Conversely, if
$M(z)x=-x$, set $v=-z(I-zA)^{-1}Bx$. Then $Cv=x$ and the preceding
equation gives $v=zWv$. In particular, $C$ is injective on the range
of $E_\lambda$. Since $D_\lambda=(CE_\lambda)(CE_\lambda)^*$,
its rank equals the multiplicity of $\lambda$.

At a regular time both inverses in \eqref{eq:resolvent} exist for
$\eta=-1$ and $z=e^{it}$. Taking a radial limit from $|z|<1$ and
using $CC^*=I$ gives
\[
 T_t=C\,i(I+zW)(I-zW)^{-1}C^* .
\]
On the eigenspace for $\lambda$, the middle factor is
$i(1+z\lambda)/(1-z\lambda)=c_\lambda(t)$. This proves
\eqref{eq:cot}. At $t=u+\delta$ only the term for $\lambda=e^{-iu}$
has a pole, with scalar coefficient $-2/\delta+O(\delta)$.
All the other terms remain bounded. The isomorphism gives the rank
in \eqref{eq:residue}.
\end{proof}

\subsection{Which directions can contribute to a negative score?}

For a regular $0<t\le\pi$ let $\ell(t)$ be the total number of visits
to $-1$ in $(0,t)$, with a visit at $u$ counted
$r_u=\dim\ker(I+M_u)$ times. Define the fixed subspace
\[
 \mathcal L_t=
 \left(\sum_{0<u<t:\,-1\in\spec(M_u)}
            \operatorname{im}D_{e^{-iu}}\right)^\perp .
\]
Its codimension is at most $\ell(t)$ by \eqref{eq:residue}. For any
$v\in\mathcal L_t$, each term in \eqref{eq:cot} with a pole in
$(0,t)$ has weight $v^*D_\lambda v=0$. Its contribution to
$v^*T_\tau v$ vanishes at regular times and extends by zero across
the pole. Every remaining scalar coefficient is increasing, since
\[
 c_\lambda'(\tau)=\tfrac12(1+c_\lambda(\tau)^2).
\]
The weights $v^*D_\lambda v$ are nonnegative. We have proved
\begin{equation}\label{eq:compressed}
                   v^*T_t v\ge v^*T_0v\qquad(v\in\mathcal L_t).
\end{equation}
The vectors removed at different poles need not be orthogonal.
Taking their span ensures that the \emph{same} vector can be used
on both sides of the comparison.

Suppose now that $M_t$ has no real eigenvalue and let $P$ be the
negative spectral projection of $T_t$. Then $H_t=I-2P$.
If $v\in\operatorname{im}P\cap\mathcal L_t$, we have
\[
             0\ge v^*T_tv\ge \tan(\alpha/2)\,v^*Sv.
\]
In particular $v^*Sv\le0$. Complete an orthonormal basis of this
intersection to one of $\operatorname{im}P$. The number of extra
vectors needed is at most $\operatorname{codim}\mathcal L_t\le\ell(t)$,
and each unit vector contributes at most one to the trace of $S$ on
this space. Thus $\tr(SP)\le\ell(t)$, and $\tr S=0$ gives
\begin{equation}\label{eq:scorecross}
                \score(t)=-\frac2n\tr(SP)\ge-\frac{2\ell(t)}{n}.
\end{equation}
Only the sign of $\tan(\alpha/2)$ mattered. This is why the estimate
for negative correlation can avoid a factor of $1/s$.

\subsection{How many eigenvalues can reach the cut?}

Put $\rho=\pi-\alpha$. We need to account for the angular travel
of \emph{all} the eigenvalues, including those that do not reach
the cut. We first establish a lower bound on their individual
speeds which is valid through collisions.

\begin{lemma}\label{lem:advance}
On an interval of regular times, let
$-\pi<\theta_1(t)\le\cdots\le\theta_n(t)<\pi$ be the ordered
principal arguments of the eigenvalues of $M_t$. For two points
$u<v$ in that interval,
\begin{equation}\label{eq:advance}
 \theta_j(v)-\theta_j(u)\ge v-u,\qquad
 \sum_j\big(\theta_j(v)-\theta_j(u)\big)=q(v-u).
\end{equation}
\end{lemma}
\begin{proof}
For a fixed unit vector $x$, write $y(t)=x^*T_t x$.
The numbers $a_\lambda=x^*D_\lambda x$ are nonnegative and sum
to one. From \eqref{eq:cot} and the scalar derivative above,
\[
 y'(t)=\frac12\sum_\lambda a_\lambda(1+c_\lambda(t)^2)
        \ge \frac12(1+y(t)^2).
\]
Here we used that the mean of the squares is at least the square
of the mean. Consequently $(2\arctan y(t))'\ge1$. Integration gives
\[
 2\arctan(x^*T_v x)\ge 2\arctan(x^*T_u x)+(v-u)
\]
for every fixed unit vector $x$. Take the maximum over such vectors
in a fixed $j$-dimensional subspace and then the minimum over all
these subspaces. Since the scalar arctangent is increasing, the
min--max principle gives twice the arctangent of the $j$th smallest
eigenvalue of $T$ on each side. These are exactly the ordered
principal arguments. This reasoning requires no differentiable
choice of eigenvectors.

The ordered arguments are continuous on the interval, by the same
min--max formula and continuity of $T_t$. By \eqref{eq:perturb},
$\exp(i\sum_j\theta_j(t))=\det M_t=e^{iqt}$. Hence the continuous
function $\sum_j\theta_j(t)-qt$ takes values in $2\pi\mathbb Z$
and is constant there. This proves the second assertion.
\end{proof}

\begin{lemma}\label{lem:cross}
For a regular $0<t\le\pi$,
\begin{equation}\label{eq:crosscount}
 \frac{\ell(t)}n\le\frac{bt}{\rho},\qquad
 \frac{\ell(t)}n\le\frac{(b-1)t}{\rho}+\frac{bt^2}{\rho^2}.
\end{equation}
\end{lemma}
\begin{proof}
Let $a_+=\max\{a,0\}$. First measure how far the principal angles
have moved beyond $\alpha$, the larger of the two starting angles.
We will also do the same calculation with a moving threshold
$\alpha+t$, which discounts the advance of at least $t$ by every
eigenvalue. For $\gamma=0,1$ define
\[
            F_\gamma(t)=\sum_{j=1}^n
                         (\theta_j(t)-\alpha-\gamma t)_+ .
\]
Both functions start at zero. In a regular interval each argument
of the positive part is nondecreasing by \eqref{eq:advance}. Taking
the positive part reduces its increment or leaves it unchanged.
Thus the total increase of $F_\gamma$ over any such interval of
length $h$ is at most $(q-\gamma n)h$.

At a pole $u$, exactly $r_u$ eigenvalues of $T$ tend to $+\infty$
on the left and $-\infty$ on the right. To see the count, apply the
min--max principle to \eqref{eq:residue}. The bounded remainder
shifts each ordered eigenvalue by at most its operator norm, while
the leading term has precisely $r_u$ nonzero eigenvalues, all of
the indicated sign. The remaining eigenvalues stay bounded. Their
angles therefore stay away from the cut and have the same limiting
multiset on both sides, by continuity of the spectrum of $M_t$.
The $r_u$ angles reaching the cut go from the left limit $\pi$ to
the right limit $-\pi$. Hence the drop in $F_\gamma$ is exactly
$r_u(\rho-\gamma u)_+$.

Sum the increases and drops, using $F_\gamma(t)\ge0$ at the end.
With $u$ ranging over poles in $(0,t)$ this yields
\[
 (\rho-\gamma t)\ell(t)
  \le\sum_u r_u(\rho-\gamma u)_+
  \le(q-\gamma n)t.
\]
The case $\gamma=0$ proves the first bound in \eqref{eq:crosscount}.
For $\gamma=1$, rearrange to get
$\rho\ell(t)\le(q-n)t+t\ell(t)$ and substitute the first bound in
the last term. This gives the second bound, even if $t\ge\rho$.
\end{proof}

Write $a_-=\max\{-a,0\}$. Combining \eqref{eq:scorecross} with
Lemma~\ref{lem:cross} and using evenness, we obtain
\begin{equation}\label{eq:negative}
 (\score(t))_-\le
       \frac{2(b-1)|t|}{\rho}+\frac{2bt^2}{\rho^2}
       \quad\text{for almost every }t\in[-\pi,\pi].
\end{equation}
The excluded times with a real eigenvalue form a finite set.

\section{Averaging the score and proving the bound}\label{sec:balance}

There are two requirements on the average. It must place substantial
weight on $|t|\le s/(2b)$, where \eqref{eq:core} is nonnegative,
while keeping the two moments in \eqref{eq:negative} small.
It must also give little
weight to the highest frequencies, where \eqref{eq:locality} is
weakest. Both properties follow from a sine sequence that goes to
zero at the two ends of its index interval.

\subsection{The kernel and its Fourier coefficients}

For $k\ge34$ set
\begin{equation}\label{eq:kernel}
 a_j=\sqrt{\frac2k}\sin\frac{\pi j}{k}\quad(1\le j\le k-1),
 \qquad
 J(t)=\left|\sum_{j=1}^{k-1}a_je^{ijt}\right|^2,
\end{equation}
and extend $a_j$ by zero outside the indicated range. The restriction
on $k$ will follow automatically in the only case we need.
The kernel is even and nonnegative, of degree $k-2$. Expanding
the square gives
\[
 \widehat J_\ell=\sum_j a_j a_{j+\ell},\qquad
 \int J(t)\dd\mu(t)=\sum_j a_j^2=1.
\]
The last equality follows from $2\sin^2 x=1-\cos(2x)$ by geometric
summation.

\begin{lemma}\label{lem:upper}
For the score of any circuit in the theorem, if $k\ge34$ then
\begin{equation}\label{eq:upperaverage}
              \left|\int J(t)\score(t)\dd\mu(t)\right|
                      <\frac{2000}{k^3}.
\end{equation}
\end{lemma}
\begin{proof}
Write a positive frequency in the support of $J$ as $\ell=k-u$,
where $2\le u\le k-1$. The two sequences in the product defining
$\widehat J_{k-u}$ overlap in just $u-1$ positions. Reflect the
second sine about $\pi/2$ to obtain
\begin{align*}
 \widehat J_{k-u}
 &=\frac2k\sum_{j=1}^{u-1}\sin\frac{\pi j}{k}
                          \sin\frac{\pi(u-j)}{k}\\
 &\le\frac{2\pi^2}{k^3}\sum_{j=1}^{u-1}j(u-j)
  =\frac{\pi^2(u^3-u)}{3k^3}.
\end{align*}
On the other hand, $\big|\widehat{\score}_{k-u}\big|\le2^{-(u+1)/2}$
by \eqref{eq:locality}, since $L=k+1$. The constant coefficient
of $\score$ vanishes. Pairing the two Fourier expansions and
including the negative frequencies therefore gives
\[
 \left|\int J\score\dd\mu\right|
 \le\frac{2\pi^2}{3\sqrt2\,k^3}
        \sum_{u=2}^\infty (u^3-u)2^{-u/2}.
\]
Using $u^3-u=6\binom{u+1}{3}$, the series at $x=1/\sqrt2$ is
$6x^2/(1-x)^4$. Thus the coefficient of $k^{-3}$ is at most
$2\pi^2 x/(1-x)^4<2000$, using $x<0.71$ and $\pi<22/7$.
\end{proof}

\subsection{Height and moments}

\begin{lemma}\label{lem:kernel}
For $k\ge34$ the kernel satisfies
\begin{align}
  J(t)&\ge 3k/4\qquad (|t|\le1/(2k)),\label{eq:height}\\
  \int |t|J(t)\dd\mu(t)&\le \frac{\pi}{k}+\frac{\pi^2}{2k^2},
  \qquad
  \int t^2J(t)\dd\mu(t)\le\frac{\pi^4}{4k^2}.\label{eq:moments}
\end{align}
\end{lemma}
\begin{proof}
Multiply the sum in \eqref{eq:kernel} by $e^{-ikt/2}$, which leaves
its magnitude unchanged. For $|t|\le1/(2k)$ every phase
$(j-k/2)t$ has magnitude at most $1/4$. Bounding the real part of
each term from below gives
\[
 J(t)\ge\cos^2(1/4)\Big(\sum_{j=1}^{k-1}a_j\Big)^2
       =\cos^2(1/4)\frac2k\cot^2\frac{\pi}{2k}.
\]
For the equality, sum the geometric series with ratio $e^{i\pi/k}$
and take imaginary parts. Using $\sin x\le x$ for $x\ge0$,
\[
 \frac{J(t)}k\ge
 \frac8{\pi^2}\cos^2(1/4)\cos^2(\pi/68)>\frac34.
\]
The final inequality follows already from $\cos x\ge1-x^2/2$
and $\pi<22/7$.

For the moments first compute $\widehat J_1$. The addition formula
for the sine gives
\[
 a_{j-1}+a_{j+1}=2\cos(\pi/k)a_j \qquad (1\le j\le k-1)
\]
including the endpoints since $a_0=a_k=0$. Multiply by $a_j$ and
sum over $j$ to obtain $\widehat J_1=\cos(\pi/k)$.
For the chord length $y=2\sin(|t|/2)$ this gives
\[
 \int y^2J(t)\dd\mu(t)
   =2(1-\widehat J_1)=2(1-\cos(\pi/k))\le\pi^2/k^2 .
\]
On $[-\pi,\pi]$ we have $|t|\le\pi y/2$ and
\[
 0\le |t|-y\le |t|^3/24\le \pi^3 y^2/96\le y^2/2 .
\]
The first inequality comparing arc and chord follows from concavity
of the sine on $[0,\pi/2]$. The cubic error follows from
$\sin x\ge x-x^3/6$. Thus $t^2\le\pi^2y^2/4$ and
$|t|\le y+y^2/2$. Integrate the two bounds and apply Cauchy--Schwarz
to $\int yJ\dd\mu$ using $\int J\dd\mu=1$.
\end{proof}

\subsection{The final comparison}
\begin{proof}[Proof of Theorem~\ref{thm:main}]
Recall $b=2m/n$, $s=\sin\alpha$, $L=\log_2 n$ and $k=L-1$.
Suppose for a contradiction that
\begin{equation}\label{eq:contradiction}
                         b< L\sqrt{s}/6.
\end{equation}
By Lemma~\ref{lem:rank} and \eqref{eq:entropy}, $b\ge1$ and
$b\ge ks$. These simple estimates deal with small dimensions and
with the larger angles. In detail, $b\ge1$ forces $L>6$ and
$b^2\ge ks$ forces $L^2>36(L-1)$. The latter inequality fails
for integers $7\le L\le34$, so $L\ge35$ and $k\ge34$.
Also $ks\le b<L\sqrt{s}/6$ gives
\[
 \sqrt{s}<\frac{L}{6k}\le\frac{35}{204},\qquad
 \frac{b}{k}<\left(\frac{35}{204}\right)^2 .
\]
Since $(35/204)^2<0.03-0.03^3/6\le\sin(0.03)$, we have
\begin{equation}\label{eq:range}
 k\ge34,\qquad \alpha<0.03,\qquad b/k<0.03,\qquad
 \frac{s}{2b}\le\frac1{2k}.
\end{equation}
The last inequality again uses $b\ge ks$.

On $|t|\le s/(2b)$, the lower bound in \eqref{eq:core} is the
nonnegative triangle $1-2b|t|/s$. By \eqref{eq:range} the entire
triangle lies in the interval where $J\ge3k/4$. Consequently
\begin{equation}\label{eq:triangle}
 \int_{|t|\le s/(2b)}J(t)\score(t)\dd\mu(t)
 \ \ge\ \frac{3k}{4}\cdot\frac1{2\pi}\cdot\frac{s}{2b}
 \ =\ \frac{3ks}{16\pi b}.
\end{equation}
On the rest of the circle keep only the negative contribution,
using \eqref{eq:negative}. Both moment integrals can be enlarged to
the whole circle. With $\rho=\pi-\alpha$, \eqref{eq:moments} yields
\[
 \int J\score\dd\mu
 \ge \frac{3ks}{16\pi b}
   -\frac{2(b-1)}{\rho}
           \left(\frac{\pi}{k}+\frac{\pi^2}{2k^2}\right)
   -\frac{2b}{\rho^2}\frac{\pi^4}{4k^2}.
\]
Compare this with \eqref{eq:upperaverage}, multiply by $k$, and
bound $b-1$ by $b$ only in the term of order $1/k$ after multiplication.
We get
\begin{align}
 \frac{3k^2s}{16\pi b}
 &\le\frac{2\pi}{\rho}(b-1)
    +\left(\frac{\pi^2}{\rho}+\frac{\pi^4}{2\rho^2}\right)
                         \frac{b}{k}+\frac{2000}{k^2}\notag\\
 &\le 2.02(b-1)+9\frac{b}{k}+\frac{2000}{k^2}
  <2.02b .\label{eq:balance}
\end{align}
Indeed $\rho\ge\pi-0.03$ gives $2\pi/\rho<2.02$ and
$\pi^2/\rho+\pi^4/(2\rho^2)<9$. The remaining terms are at most
$9\cdot0.03+2000/34^2<2.02$. Keeping $b-1$ in the leading term
pays for these errors.

But \eqref{eq:contradiction} forces
\[
 \frac{3k^2s}{16\pi b^2}>
      \frac{27}{4\pi}\left(\frac{k}{L}\right)^2
 \ge \frac{27}{4\pi}\left(\frac{34}{35}\right)^2
 >2.02,
\]
contradicting \eqref{eq:balance}. The numerical comparisons use
only $3.14<\pi<22/7$. This proves $b\ge L\sqrt{s}/6$ and therefore
$m\ge n\sqrt{s}\log_2 n/12$.
\end{proof}

\section{The angle dependence}
For each fixed $0<\alpha\le\pi/4$, Theorem~\ref{thm:main} forces
order $n\log n$ gates. For a varying angle the proof distinguishes two
ways to lose correlation with the target. The width of the positive
interval reflects the distance $\sin\alpha$ to the wrong semicircle.
The estimate on the negative part reflects the much larger angular
distance $\pi-\alpha$ to the first possible pole. Balancing these
two contributions produces a square root. Whether that square root
describes the actual cost of computation is open.

One possibility, motivated by the readout calculation in the foreword
and the question in \cite{open}, is a loss of order $\log(1/s)$
until the unrestricted scalar lower bound becomes dominant. A uniform
version of that conjectural scale is
\[
 n\max\!\left\{\sqrt{\log n},\,
                 \frac{\log n}{\log(2+1/s)}\right\},\qquad
 s=\sin\alpha>0 .
\]
The two terms in this proposed scale meet when $\log(2+1/s)$ is of
order $\sqrt{\log n}$. This is distinct from the crossover
$s\asymp1/\log n$ for the two \emph{proved} lower bounds in
\eqref{eq:comparison}. Closing the gap between the spectral estimate
and a logarithmic loss remains open even in the real Walsh model.

\end{document}